\documentclass[11pt]{article}
\usepackage[T1]{fontenc}
\usepackage[utf8]{inputenc}
\usepackage{lmodern}
\usepackage[a4paper,margin=1in]{geometry}
\usepackage{microtype}
\usepackage{amsmath,amssymb}
\usepackage{graphicx}
\usepackage{float}
\usepackage{booktabs}
\usepackage{tabularx}
\usepackage{array}
\usepackage{multirow}
\usepackage{enumitem}
\usepackage{xcolor}
\usepackage{fvextra}
\fvset{breaksymbolleft={},breakindent=1em}
\usepackage[numbers,sort&compress]{natbib}
\usepackage[colorlinks=true,linkcolor=blue!50!black,citecolor=blue!50!black,urlcolor=blue!50!black]{hyperref}
\hypersetup{pdftitle={Small Coding Agents Fail at the Edit, Not the Search: An Error Budget for Gemma 4 on Grader-Faithful Software Tasks},pdfauthor={Harsh Patel}}
\usepackage[capitalise,noabbrev]{cleveref}
\usepackage{xurl}
\usepackage{orcidlink}

\newcolumntype{L}{>{\raggedright\arraybackslash}X}
\setlist{itemsep=2pt,topsep=4pt}

\title{\textbf{Small Coding Agents Fail at the Edit, Not the Search}\\[6pt]
\large An Error Budget for Gemma 4 on Grader-Faithful Software Tasks}
\author{Harsh Patel\,\orcidlink{0009-0005-1704-811X}\\[2pt]
\normalsize Independent Researcher\\
\normalsize \href{mailto:harshpatel2898@gmail.com}{\textcolor{black}{harshpatel2898@gmail.com}}}
\date{December 2026}

\begin{document}
\maketitle

\begin{abstract}
Small language models that run on a single consumer GPU are widely expected to fail at repository-level software tasks because they cannot navigate a codebase. I test this expectation for the two smallest Gemma~4 models, E2B and E4B, on 100 issue-resolution tasks from 15 small and mid-sized Python libraries. Every candidate patch the models produce, about 50 per task, is graded offline against the task's held-out tests, which assigns each task to one term of an \emph{error budget}. With E4B, the agent's own patch solves 23 tasks, test-time selection among the candidates adds 7, a further 7 have a correct candidate that selection fails to pick, and 63 have no correct candidate at all. For E2B the four terms are 8, 8, 15 and 69. Three findings follow. First, locating the code is not the main loss. The site where the agent edits overlaps the reference fix on 61 (E4B) and 50 (E2B) of the 100 tasks, and sampling 8 edits directly at a region of the reference fix yields a correct edit on 24 of 85 tasks for E4B, against 22 at the agent's own site; for E2B the figures are 22 against 15 of 100. Second, selecting by agreement with tests the model writes itself recovers part of the gap, taking E4B from 23 to 30 tasks without losing any, but it is limited by those tests: E2B writes a correct fix for 26 of the 49 single-site tasks, nearly as many as E4B's 28, yet picks 13 where E4B picks 21. Third, writing the fix is the dominant loss, and it concentrates on fixes that touch several places: E4B produces a correct fix for 57\% of single-site tasks but 18\% of multi-site ones. The same split appears in the agents' own unconstrained patches and on 344 further tasks, and LoRA fine-tuning on a few hundred examples does not move it. I also document seven silent failure modes of the competition's offline evaluation kit and a train/serve attention-mask mismatch that affects LoRA training for Gemma~4. I release 444 execution-verified tasks, 13,829 graded candidate patches as a patch-selection benchmark, call graphs, training data and code; the budget can be recomputed on a CPU.
\end{abstract}

\section{Introduction}
\label{sec:intro}

Coding agents built on large language models now resolve a meaningful share of real GitHub issues~\citep{jimenez2024swebench,yang2024sweagent,wang2025openhands}. Most of this progress has been reported with large hosted models, and a natural question is how much of it carries over to small models that run locally on one GPU. The Gemma~4 Developer Agent competition on Kaggle poses this question for Gemma~4 E2B and E4B, the two smallest models of the family. Its materials name navigation as the obstacle (``large codebases are hard to navigate'') and ship code graphs and embeddings as agent tools. A concurrent study~\citep{bellam2026structural} finds that such structural tools raise function-level localization for E2B and E4B by 7--8 points, but it does not measure whether better localization leads to more resolved tasks.

This paper asks a prior question: when a small model fails a task, at which step does it fail? To resolve an issue, an agent must \emph{find} the code that has to change, \emph{write} a correct change and, if it produces more than one attempt, \emph{pick} a correct one. The three steps fail for different reasons and call for different remedies: retrieval tools for the first, better edit generation or training for the second, better selection for the third. An aggregate resolve rate does not tell them apart.

\begin{figure}[t]
  \centering
  \includegraphics[width=\linewidth]{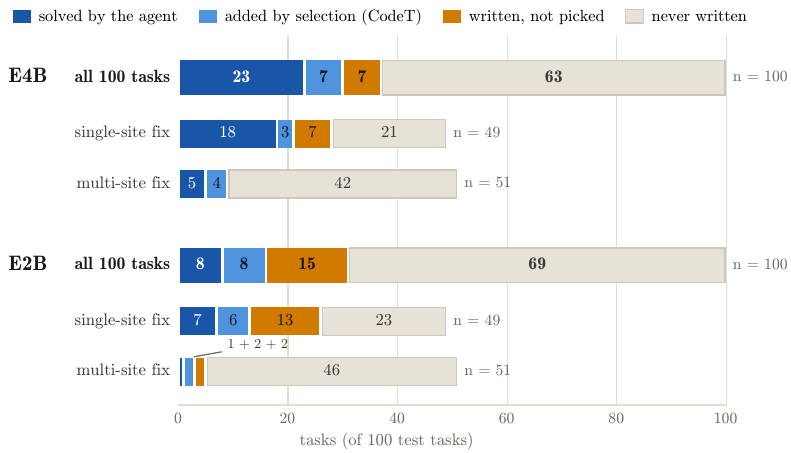}
  \caption{The error budget on the 100 test tasks, for the largest candidate pool of each model (pool B for E4B, pool C for E2B; \cref{tab:pools}). Each task is in one bin: solved by the agent's own patch (dark blue); added by test-time selection with CodeT (light blue); written, meaning that some candidate passes the held-out tests, but not picked (amber); or never written, meaning that no candidate passes (grey). The lower bars split the tasks by their reference fix: single-site (one changed block in one non-test file) or multi-site. E2B's selection gain is net (9 gained, 1 lost). E4B's agent count is 23, not the 24 of its baseline run, because one flaky task (starlette\_3720) is counted as unresolved.}
  \label{fig:budget}
\end{figure}

I separate them with an \emph{error budget} (\cref{fig:budget}). For each of 100 test tasks I collect about 50 candidate patches: the agent's own patch, the patches of four further agent runs, and edits resampled at the site the agent edited. I then grade every candidate offline with the task's held-out tests. Each task falls into one of four bins. It is \emph{solved by the agent} if the agent's own patch passes; \emph{added by selection} if the agent's patch fails but the candidate chosen by a test-time selection rule passes; \emph{written but not picked} if some candidate passes but the rule chooses another; and \emph{unwritten} if no candidate passes. Selection can also discard a correct agent patch. This happens for one E2B task, and I report the selection bin net of such losses. Finding has no bin of its own, because a task can be lost at the wrong location or at the right one. I size it separately, by resampling at the location of the reference fix (\cref{sec:find}).

The budget is lopsided. For both models the largest term by far is \emph{unwritten}: 63 of 100 tasks for E4B and 69 for E2B have no correct patch among roughly 50 candidates. This loss concentrates on tasks whose reference fix changes several blocks or files, and it appears in the agents' own free-form patches as well as in resampled single-region edits. Selection recovers some tasks, seven for E4B and eight for E2B, and then runs into the quality of the tests the model can write. Handing the sampler a region of the reference fix rescues only a handful of tasks. I read that number as a lower bound on what finding costs; for E2B it is about as large as the gain from selection. Finally, neither a retrieval tool for the agent nor graph-derived context in the edit prompt changes outcomes detectably at this sample size.

These conclusions have a narrow scope. The libraries are small and mid-sized, the two models belong to one family, and most configurations were run once. The candidate sources and selection rules were developed while looking at graded outcomes on the same 100 test tasks. The remaining 344 tasks of the pool were not used for development, and they serve as a replication of the writing result only. \Cref{sec:limitations} discusses these limits in detail.

\paragraph{Contributions.}
\begin{itemize}
  \item \textbf{A grader-faithful testbed} (\cref{sec:testbed}). I build 444 tasks from 15 permissively licensed Python libraries. Each task fails with an empty patch and passes twice with its reference fix under the competition's unmodified grader, which is what I mean by grader-faithful. Building the testbed exposed seven silent failure modes in the offline environment of the competition's evaluation kit, six of them with a measured effect.
  \item \textbf{An error budget for Gemma~4 E2B and E4B} (\cref{sec:method,sec:find,sec:pick,sec:write}), built from exhaustively graded candidate pools, with paired comparisons and an analysis of why written fixes are not picked.
  \item \textbf{The multi-site wall} (\cref{sec:write}). E4B writes a correct fix for 57\% of the tasks whose reference fix is a single block and for 18\% of the tasks whose fix spans several blocks or files. The split holds for the agents' own unconstrained patches and for tasks without a leak flag, and it recurs on the 344 training tasks.
  \item \textbf{A negative fine-tuning result with a mechanism} (\cref{sec:ft}). Supervised fine-tuning (SFT) on reference fixes, self-distillation and direct preference optimization (DPO) on E4B do not raise the correctness of edits; the adapters learn the size and shape of their training targets instead. A train/serve consistency check exposed a silent attention-mask bug in my low-rank adaptation (LoRA) trainer.
  \item \textbf{Released artifacts} (\cref{sec:availability}): the tasks, verification reports, call graphs, agent patches, every candidate with its test-time signals and grade (a patch-selection benchmark, \cref{app:benchmark}), training data, the dated experiment log and all code.
\end{itemize}
A shorter version of this paper was submitted to the competition's paper track; \cref{app:changes} lists what this version adds.

\section{Related work}
\label{sec:related}

\paragraph{Benchmarks for issue resolution and their validity.} SWE-bench~\citep{jimenez2024swebench} established the format I follow: a task is a repository snapshot and an issue, and a patch is graded by the tests of the pull request that fixed the issue. A task is valid only if those tests fail before the fix and pass after it, the same criterion that earlier bug datasets such as Defects4J~\citep{just2014defects4j} and BugsInPy~\citep{widyasari2020bugsinpy} apply. Later benchmarks extend the format to continuously collected tasks that postdate model training~\citep{zhang2025swebenchlive,badertdinov2025swerebench} and to large sets of executable training environments~\citep{pan2025swegym,jain2025r2egym,yang2025swesmith}.

How far such benchmarks can be trusted is an active question. SWE-bench Verified~\citep{chowdhury2024swebenchverified} retained 500 tasks after human annotators flagged underspecified statements, overly specific tests and environments that fail whatever the patch. SWE-Bench+~\citep{aleithan2024swebenchplus} found issue texts that contain the solution and tests too weak to reject wrong patches. UTBoost~\citep{yu2025utboost} augments insufficient tests and finds patches that were wrongly labelled as passing, and PatchDiff~\citep{wang2025solved} finds that many plausible patches behave differently from the reference fix. On contamination, \citet{liang2025illusion} showed that frontier models can name the files to edit from the issue text alone far more often on SWE-bench than on other repositories, and a decontaminated benchmark suggests that the scores of some models are inflated~\citep{badertdinov2025swerebench}. My testbed inherits all of these concerns at small scale. I verify every task twice under the unmodified grader and flag statements that name code the fix introduces, but I did not audit the statements by hand, and Gemma~4 may have seen the libraries (\cref{sec:pool}).

\paragraph{Agents and localization.} SWE-agent~\citep{yang2024sweagent}, OpenHands~\citep{wang2025openhands} and AutoCodeRover~\citep{zhang2024autocoderover} let a model navigate, edit and test inside a repository. Agentless~\citep{xia2025agentless} showed that a fixed pipeline of localization, sampled repair and test-based validation is competitive with such agents; my resampling procedure borrows its repair and validation stages. All of these systems were developed and evaluated mainly with large models. The agent I start from is a small, budget-limited configuration of the same kind~\citep{henao2026budgetfit}, published for the competition.

A separate line of work targets localization itself. BM25~\citep{robertson2009bm25} is the retrieval baseline of SWE-bench and the file retriever of SWE-Fixer~\citep{xie2025swefixer}. For issue localization, graph-guided search~\citep{ouyang2025repograph,chen2025locagent,jiang2025cosil} and trained rerankers~\citep{reddy2026swerank} report higher accuracy, and RepoGraph and LocAgent also report more resolved issues when their output is given to large models. For Gemma~4 E2B and E4B, \citet{bellam2026structural} shows that structural tools improve function-level localization, without measuring repair. I do not propose a locator. I measure the other end: how many tasks are rescued when the sampler is given a region of the reference fix (\cref{sec:refsite}).

\paragraph{Sampling and selection.} Sampling many candidates raises \emph{coverage}, the share of problems with at least one correct sample. \citet{brown2024monkeys} found that coverage grows roughly log-linearly with the number of samples across several tasks, and that picking the correct sample remains the bottleneck when no automatic verifier exists; CodeMonkeys~\citep{ehrlich2025codemonkeys} reports the same gap on SWE-bench, and \citet{sunkaraneni2026amplification} study this kind of amplification for weak models. The distinction between coverage and picked accuracy is the distinction between my \emph{written} and \emph{picked} counts.

Without access to the held-out tests, a selector must rely on agreement among candidates or on a verifier. AlphaCode~\citep{li2022alphacode} filters samples with the example tests and clusters the survivors by their behaviour on generated inputs. CodeT~\citep{chen2023codet}, the rule I use, has the model write tests and scores each group of candidates by the number of tests it passes times the size of the group. MBR-Exec~\citep{shi2022mbrexec} picks the candidate whose execution results agree with most others. Other approaches learn the selector: LEVER~\citep{ni2023lever} trains a verifier on execution results; Coder-Reviewer~\citep{zhang2023coderreviewer} adds the likelihood of the task given the program; and S*~\citep{li2025sstar} generates inputs that distinguish two candidates. For repository tasks, SWE-Gym and R2E-Gym train verifiers on agent trajectories~\citep{pan2025swegym,jain2025r2egym}, and DEI~\citep{zhang2025dei} reranks the patches of several different agents.

Generated tests are a selection signal of their own. SWT-bench~\citep{mundler2024swtbench} shows that tests generated from an issue can filter proposed fixes, Otter~\citep{ahmed2025otter} generates such tests before any patch exists, and AssertFlip~\citep{khatib2025assertflip} first writes a test that passes on the buggy code and then inverts its assertion, a technique I use for part of the tests in my larger pools. Two results bound what this kind of selection can deliver. \citet{stroebl2024limits} show that a verifier with false positives caps the accuracy that resampling can reach, and that weaker models have higher false-positive rates on unit-test verifiers. R2E-Gym reports that verifiers built from generated tests discriminate only weakly between correct and incorrect patches~\citep{jain2025r2egym}. Revising a candidate with execution feedback is a further option, but \citet{olausson2024selfrepair} found that its gains are modest once the extra samples are counted. My results for E2B and E4B agree with all three observations. The contribution here is not a new selection method but a complete account: every candidate is graded, so the written-but-not-picked term and its causes (\cref{tab:misses}) are counted rather than estimated.

\paragraph{Why patches fail.} Studies of agent trajectories find that failed runs of large-model agents usually reach the right files~\citep{majgaonkar2025trajectories} and that capable agents often fail after reaching the right code~\citep{kim2026coherence}. A taxonomy of failures attributes most agentic failures to flawed reasoning and cognitive deadlocks~\citep{liu2025failures}, and related work links failure to errors during execution and to recurring action patterns~\citep{chen2026beyondfinal,bouzenia2025trajectories}. I observe the same pattern for much smaller models.

The automated program repair (APR) literature provides two further reference points. First, patches that pass the available tests are often wrong~\citep{qi2015plausibility,smith2015cure}, which motivated a line of work on assessing patch correctness~\citep{xiong2018patchcorrectness}. My \emph{written} label is a pass of the held-out tests and carries this caveat. Second, fixes that change several locations are known to be both common and hard. Studies of real bug fixes find that many of them are spread over several places~\citep{zhong2015realfixes,sobreira2018dissection}, and dedicated techniques target such multi-hunk fixes~\citep{saha2019hercules,li2022dear}. For language models, \citet{nashid2025multihunk} show that repair success falls as the hunks of a fix spread across a program, and that no model in their study repairs the most dispersed class without help; the same authors find the effect for command-line coding agents~\citep{nashid2025agentic}. SWE-bench itself noted that model-generated patches are shorter and simpler than reference patches~\citep{jimenez2024swebench}. That multi-site fixes are hard is therefore not a new observation. What this paper adds is a measurement for small models with every candidate graded: how large the gap is, that it holds for free-form agent patches as well as for single-region edits, and how it compares with the losses from finding and picking.

\paragraph{Training small models for software engineering.} Open-weight models for issue resolution have been trained on agent trajectories~\citep{pan2025swegym,jain2025r2egym,yang2025swesmith}, on data that mirrors the development process~\citep{ma2024lingma}, as a retriever paired with a trained editor~\citep{xie2025swefixer}, and by reinforcement learning with a patch-similarity reward~\citep{wei2025swerl}. All of these use thousands of training instances or more. Fine-tuning a model on its own verified outputs goes back to STaR~\citep{zelikman2022star} and ReST$^{EM}$~\citep{singh2024restem}, and DPO~\citep{rafailov2023dpo} has been applied to code with self-generated, execution-verified preference pairs~\citep{zhang2025codedpo}. LoRA~\citep{hu2021lora} makes such training feasible on one GPU, although it learns less than full fine-tuning on code~\citep{biderman2024lora}. Closest to my setting, a public kit for this competition reports no significant gain from E4B adapters trained on the model's own successful attempts~\citep{gluzdov2026kit}. My study is narrower than the large-scale work, with a few hundred edit-level examples for one small model, and it adds an analysis of what the adapters learn instead (\cref{sec:ft}).

\paragraph{Evaluation infrastructure and Gemma's attention.} Execution-based evaluation is only as sound as its environments. Besides the SWE-bench Verified audit, an analysis of agent logs found defects in the SWE-bench platform itself~\citep{chen2026beyondfinal}; dependency conflicts are a known source of build failures in the Python ecosystem~\citep{wang2020watchman}; and flaky tests make single verdicts unreliable~\citep{luo2014flaky}. Recent pipelines respond by shipping prebuilt container images~\citep{zhang2025swebenchlive,badertdinov2025swerebench,yang2025swesmith}. The competition's kit instead rebuilds each environment offline from pre-downloaded wheels, and the failure modes of~\cref{sec:soundness} are specific to that route. On the model side, Gemma~2 and Gemma~3 interleave local sliding-window attention with global attention~\citep{gemmateam2024gemma2,gemmateam2025gemma3}, and so does Gemma~4~\citep{gemma4}. A training stack must therefore construct the same window mask that the serving engine applies. In my trainer it initially did not (\cref{sec:sanity}); I report this as a practical check, not as a methodological contribution.

\section{A testbed faithful to the competition's grader}
\label{sec:testbed}

\subsection{The task pool}
\label{sec:pool}

The competition distributes an evaluation kit, which I refer to as ``the kit'': a grader, Docker and subprocess sandboxes, and a starter notebook. The grader applies a patch to a fresh snapshot of the repository, installs dependencies from a directory of pre-downloaded wheels and runs the task's held-out tests without network access. I use this grader unmodified throughout and change only its inputs, the snapshots and the wheels. I call a task \emph{grader-faithful} if, under this grader, it fails with an empty patch and passes with its reference fix in two independent runs.

\begin{figure}[t]
  \centering
  \includegraphics[width=\linewidth]{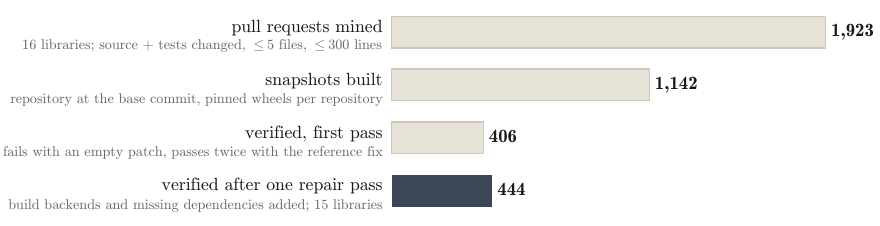}
  \caption{Building the task pool: 1,923 mined pull requests, 1,142 built snapshots, 406 verified on the first pass, 444 after one automatic environment-repair pass. Verified: fails with an empty patch and passes twice with the reference fix under the unmodified grader.}
  \label{fig:testbed}
\end{figure}

The competition's own public tasks come from four repositories, and I do not redistribute competition data, so I built a separate pool. I mined 1,923 merged pull requests from 16 permissively licensed Python libraries (click, werkzeug, tomlkit, attrs and others; none of them among the competition's four), keeping pull requests that change both source and tests and touch at most 5 files and 300 lines. From these I built 1,142 repository snapshots, with history cut at the merge base, and resolved one set of wheels per repository for Python~3.13, with the repository's own package removed. A first verification pass kept 406 tasks. One automatic repair pass, which supplies missing build backends and dependencies, raised this to \textbf{444 tasks} from 15 libraries; one library kept no task (\cref{fig:testbed}). Of the 1,142 snapshots, 90 pass with an empty patch and 608 still fail with the reference fix. \Cref{app:pool} gives the counts per repository and the causes. The problem statement of a task is the linked issue when there is one (47\% of tasks) and otherwise the title and body of the pull request. I did not audit the statements.

All agent experiments use a \textbf{test split} of 100 tasks, stratified by repository (seed 20261108). The other 344 tasks serve as training data and for one replication. The libraries are much smaller than the competition's repositories: the snapshots of the test split have a median of 31.5 non-test source files and 9,592.5 lines, against 506 files and 34,761 lines for the competition's public tasks. They are also popular, so Gemma~4 may have seen them, and their fixes, during pre-training.

\subsection{Seven silent failure modes}
\label{sec:soundness}

Building the pool exposed a series of failures in the kit's offline environment. All of them are silent: nothing raises an error, and the only visible effect is that a task can never pass, or that it passes without any fix. \Cref{tab:soundness} lists them.

Their combined effect on the competition's own data is large. On the 129 public tasks, with the public wheel directory, the Docker backend and a fresh cache, only 12 tasks verify, that is, fail with an empty patch and pass with the reference fix. After I repair the input-side failures of~\cref{tab:soundness}, 104 do. For six of the seven failure modes I measured an effect; for the silent editable install I report only the mechanism, because its effect overlaps with the others.

\begin{table}[t]
\centering
\caption{Silent failure modes of the kit's offline environment (snapshots: my 1,142; public tasks: the competition's 129).}
\label{tab:soundness}
\small
\begin{tabularx}{\linewidth}{@{}>{\raggedright\arraybackslash}p{3.1cm}LL@{}}
\toprule
Failure & Mechanism & Measured effect\\
\midrule
Own-package shadowing & the repository's own release, present in the wheel directory, replaces the editable checkout & 36 of 129 public tasks pass with an empty patch\\
Name-keyed cache & unpacked wheels are cached under a fixed name & a stale cache verifies 39 public tasks, a fresh one 12\\
Sandbox leak & the starter notebook's subprocess sandbox sees host packages & verdict differs from Docker's on 11 public tasks\\
Version drift & only the newest version of each package is injected & 15 snapshots break\\
Silent editable install & \texttt{pip install -e . 2>/dev/null || true} & package and plugins absent, no error\\
Missing submodules & snapshots omit git submodules & 27 snapshots break\\
Async plugin disabled & pytest runs with \texttt{-p no:anyio} & 326 snapshots can never pass\\
\bottomrule
\end{tabularx}
\end{table}

Two rows deserve comment. The disabled async plugin is the largest single loss in my own funnel: the grader runs pytest with the anyio plugin switched off, so every snapshot whose tests rely on that plugin fails even with its reference fix (326 snapshots). The sandbox-leak count is the symmetric difference between the sets of tasks that verify under the two backends: 104 under Docker, 101 under the subprocess sandbox and 97 under both. \Cref{app:pool} gives the public-task funnel stage by stage.

These observations concern the kit as a local testbed. I have no access to the competition's hidden scorer and make no claim about it. Environment failures of this kind are not unique to the kit; SWE-bench Verified removed tasks whose environments failed whatever the patch~\citep{chowdhury2024swebenchverified}. But benchmarks that ship prebuilt images fix the environment once, at construction~\citep{zhang2025swebenchlive,badertdinov2025swerebench}, whereas the kit rebuilds it from wheels at every evaluation, and that is where these failures arise.

\section{Method}
\label{sec:method}

\subsection{Models, serving and the agent}
\label{sec:setup}

I study E2B and E4B, the two smallest Gemma~4 models~\citep{gemma4}. The ``E'' stands for effective parameters: 2.3B and 4.5B, or 5.1B and 8B when the per-layer embedding tables are counted. I use the checkpoints that the competition serves, which have 4-bit weights and 16-bit activations from quantization-aware training (QAT). The models are served with vLLM~0.19.1~\citep{kwon2023vllm}, using the launch flags of the competition's scoring harness, including its reasoning configuration, on one 24\,GB GPU inside the kit's Docker sandbox.

The agent is the public Budget-Fit configuration~\citep{henao2026budgetfit}, a single agent limited to 8 minutes and 28 tool calls per task. I run it without the competition's graph and embedding tools, because those exist only for the competition's own repositories.

For each model, the first run of this agent is its \emph{baseline}. E4B resolves 24 of the 100 test tasks and E2B resolves 8. A repeat of each run resolves 20 and 13, which already shows how much a single run can vary. One E4B task (starlette\_3720) received both verdicts when the same patch was graded repeatedly. Paired analyses count it as unresolved, so the E4B baseline in those analyses is 23. \Cref{tab:agentruns} in the appendix reports four agent variants (a BM25 locator tool, reasoning switched off, temperature 1.0 and a doubled budget) together with their failure categories.

\subsection{Edit ReSampling}
\label{sec:ers}

\begin{figure}[t]
  \centering
  \includegraphics[width=\linewidth]{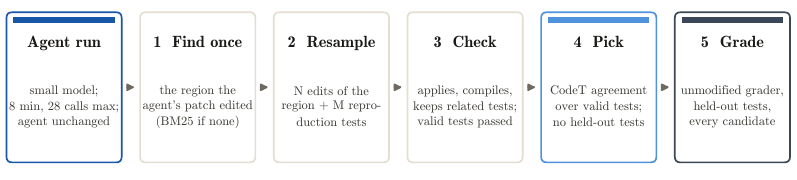}
  \caption{The ERS pipeline. The agent run is unchanged; steps 1--4 use only test-time signals, and step 5 grades every candidate offline with the held-out tests (a task is written if any candidate passes).}
  \label{fig:ers}
\end{figure}

Edit ReSampling (ERS, \cref{fig:ers}) is the procedure I use to generate candidates and to select among them. It is deliberately simple and recombines known components: sampled repair with test-based validation, as in Agentless~\citep{xia2025agentless}, applied at the site of the agent's own edit, with CodeT's agreement rule~\citep{chen2023codet} for the pick. The agent run itself is unchanged. ERS takes the agent's patch and proceeds in five steps.

\begin{enumerate}
  \item \emph{Find once.} ERS takes the file in which the agent's patch changes the most lines. The region to resample is the span of the innermost function or class definitions that enclose those changes, or a 15-line window for module-level changes. If the span exceeds 160 lines, the region is the definition with the most changes, truncated to 160 lines. If the agent left no patch, the region is the top BM25 hit for the issue text.
  \item \emph{Resample.} The same model is shown the issue, the file's imports and the region. It samples $N$ SEARCH/REPLACE edits of the region and $M$ pytest reproduction tests. The prompts are in~\cref{app:prompts}.
  \item \emph{Check.} A candidate is kept if it applies, compiles and does not break any existing test that mentions the edited module; I call the last condition the related-test check. A reproduction test is \emph{valid} if it fails on the original code and passes with at least one kept candidate. Nothing in this step uses the held-out tests.
  \item \emph{Pick.} Candidates are grouped by the set of valid tests they pass. The rule takes the group that maximizes the number of tests passed times the size of the group. From that group it returns the agent's patch if present, and otherwise the group's most frequent edit. If no test is valid, the rule keeps the agent's patch. This default is the reason few agent-solved tasks are lost.
  \item \emph{Grade.} Offline, every candidate, not only the picked one, is graded with the unmodified grader. A task is \textbf{written} if any candidate resolves it and \textbf{picked} if the chosen candidate does.
\end{enumerate}

\subsection{Candidate pools}
\label{sec:pools}

A \emph{candidate} is a patch that applies and changes the code. Edits that do not parse or apply are dropped, identical patches from different agent runs are counted once, and identical resampled edits are kept as separate candidates.

The basic sampling schedule has two rounds. The first round samples 8 edits and 4 tests. The second adds 8 revisions of the two best first-round edits, each shown the output of its failing tests, together with 8 fresh edits and 4 more tests. This gives 24 resampled edits and 8 tests per task. For E4B, an earlier sample with reasoning enabled (4 edits and 2 tests per task) is also included, for 28 edits and 10 tests.

I report three nested pools.
\begin{itemize}
  \item \textbf{Pool A} holds the agent's patch, the 24--28 resampled edits and the patches of four other agent runs, so five agent runs in all.
  \item \textbf{Pool B} adds edits sampled with reasoning enabled, either plain or conditioned on a stated root-cause hypothesis. This is nominally 24 more edits per task, plus a further round of reasoning edits for both models. Pool B also has more reproduction tests, 32--34 per task, some of them written to pass on the current code and then inverted~\citep{khatib2025assertflip}.
  \item \textbf{Pool C}, for E2B only, adds 8 whole-file edits to pool B.
\end{itemize}
The error budget of~\cref{fig:budget} uses the largest pool of each model, pool B for E4B and pool C for E2B. \Cref{app:prompts} lists the candidate labels used in the released records.

\subsection{Selection rules}
\label{sec:rules}

CodeT, as described in step 4, is the primary rule. I use four alternative rules as sensitivity checks; all of them see the same test-time signals.
\begin{itemize}
  \item \emph{Flip count} orders candidates lexicographically by whether they pass the related-test check, the number of reproduction tests they turn from failing to passing, the size of their identical-patch cluster, and whether they are the agent's patch.
  \item \emph{CodeT+agreement} orders by CodeT's group score, then by behavioural agreement with the other candidates, then by cluster size, then by shorter diff.
  \item \emph{Test score} adds the fraction of valid tests a candidate passes to the fraction of previously passing related tests it keeps passing.
  \item \emph{Behavioural agreement} counts how often a candidate's per-test outcomes match those of the other candidates on the tests whose outcome varies.
\end{itemize}
No rule reads a held-out grade, and a unit test enforces this for the built-in rules.

One decision about the rules was fixed in advance. After the five rules finished within one task of each other on E2B's pool B, and before any E4B output for pool B existed, I recorded in the experiment log that CodeT would be the rule for the E4B run (\cref{app:audit}).

\subsection{Definitions and statistics}
\label{sec:stats}

A reference fix is \emph{single-site} if it changes one non-test file and its changed lines form one block, where changed lines at most 15 lines apart are merged into a block. Otherwise it is \emph{multi-site}: it has several blocks, several files or both. An edit is \emph{usable} if it parses, applies to its region and changes it. The \emph{share of correct edits} is the fraction of all sampled edits, including unusable ones, that the grader resolves.

All comparisons are paired on the same 100 tasks. I write ``+7/$-$0, $p = 0.016$'' for seven tasks gained and none lost, with a two-sided exact sign test on the discordant tasks. I give $p$-values only for selection against the agent run inside the same pool. Between independent runs the sign test overstates significance: two E4B agent runs with identical settings at temperature 1.0 resolve 28 and 19 tasks, which the test would call significant at $p = 0.022$. Run-to-run variance is not captured by within-run tests.

Each ERS pool and each fine-tuning arm was run once. Two agent configurations per model, the baseline and temperature 1.0, were repeated with a second seed. Only one test was fixed in advance, CodeT against the agent on E4B's pool B (\cref{sec:rules}); all other sign tests are descriptive and are not corrected for multiple comparisons.

To show how much the budget depends on which tasks happened to be drawn, I also report 95\% bootstrap intervals from 10,000 resamples of the 100 test tasks, with a fixed seed, for the budget cells and for the written shares of single-site and multi-site tasks (\cref{tab:ci}). These intervals reflect task sampling only. They do not include the run-to-run variation of the models, which would need repeated runs.

\section{Find: a smaller loss than writing}
\label{sec:find}

If navigation were the main obstacle, the agents would mostly edit the wrong code, and pointing them at the right code would rescue many tasks. Neither is the case on these libraries.

\subsection{The agents usually reach the right code}

The site that ERS resamples is the site the agent edited, with BM25 as a fallback when the agent left no patch. This site overlaps the reference fix on 61 of the 100 tasks for E4B and on 50 for E2B (\cref{tab:site}). In a further 23 and 25 tasks it lies in the right file but elsewhere. The baseline runs give the same picture from a different angle. Among the unresolved attempts that produced a patch, E4B edits a definition that the reference fix also changes in 34 of 64 cases (53\%) and the right file in 81\%; E2B does so in 26 of 61 cases (43\%) and reaches the right file in 66\%. These small models therefore often fail \emph{after} reaching the right code, as has been reported for larger agents~\citep{kim2026coherence,majgaonkar2025trajectories}.

Within this pool, larger repositories do not make the agents miss more often. When the test split is divided into thirds by the number of source files (medians of 14, 31.5 and 106 files), E4B's site overlaps the reference fix on 58\%, 53\% and 73\% of the tasks, and E2B's on 52\%, 38\% and 61\% (\cref{tab:reposize}). The largest third is still far smaller than the competition's repositories, so this says nothing about navigation at that scale.

\begin{table}[t]
\centering
\caption{The resampling site (agent's edit site, BM25 fallback) relative to the reference fix, 100 test tasks. Right: the same split for the tasks no candidate solves.}
\label{tab:site}
\small
\begin{tabularx}{\linewidth}{@{}l>{\centering\arraybackslash}X>{\centering\arraybackslash}X>{\centering\arraybackslash}X>{\centering\arraybackslash}p{5.2cm}@{}}
\toprule
Model & Overlaps reference fix & Same file, elsewhere & Other file & Unwritten tasks: overlaps / elsewhere / other file\\
\midrule
E4B & 61 & 23 & 16 & 31 / 19 / 13 of 63\\
E2B & 50 & 25 & 25 & 29 / 19 / 21 of 69\\
\bottomrule
\end{tabularx}
\end{table}

\subsection{The reference location rescues few tasks}
\label{sec:refsite}

A more direct test replaces the agent's site with the right one. I sample 8 edits at one region of the reference fix instead of at the agent's site, with the same tasks and the same sampler. The region is chosen exactly as for an agent patch (\cref{sec:ers}): in the file where the reference fix changes the most lines, the innermost enclosing definitions, truncated to 160 lines.

The result is in~\cref{tab:refsite}. For E4B, the number of tasks with at least one correct edit rises from 22 to 24 of 85; 15 tomlkit tasks were not graded in that run. For E2B it rises from 15 to 22 of 100. The gain comes from the tasks where the agent's site had missed the fix. There the reference site yields a correct edit on 7 of 31 tasks for E4B and 8 of 50 for E2B, against 2 and 0 at the agent's site, a net rescue of 5 and 8 tasks. Most mislocated tasks stay unwritten even at the right place. Where the agent's site already overlapped the fix, moving to the reference region changes little: E4B goes from 20 to 17 of 54 tasks and E2B from 15 to 14 of 50. Per sampled edit, the share of correct edits moves from 20.7\% to 21.8\% for E4B and from 11.2\% to 13.5\% for E2B, where the agent-site shares are those of the first-round edits of the agent-site runs on the same tasks.

\begin{table}[t]
\centering
\caption{Tasks with at least one correct edit among 8 samples when sampling at the agent's site and at one region of the reference fix (same tasks, same sampler). The last two columns split the tasks by whether the agent's site overlapped the reference fix, and give the count at the agent's site $\to$ at the reference site.}
\label{tab:refsite}
\small
\begin{tabularx}{\linewidth}{@{}lccc>{\centering\arraybackslash}X>{\centering\arraybackslash}X@{}}
\toprule
Model & Tasks & Agent's site & Reference site & Agent's site overlapped the fix & Agent's site missed the fix\\
\midrule
E4B & 85 & 22 & 24 & 20 $\to$ 17 of 54 & 2 $\to$ 7 of 31\\
E2B & 100 & 15 & 22 & 15 $\to$ 14 of 50 & 0 $\to$ 8 of 50\\
\bottomrule
\end{tabularx}
\end{table}

Finding is therefore a measurable loss, but a modest one next to writing. Given one region of the reference fix, 72\% of the tasks for E4B and 78\% for E2B still get no correct edit among 8 samples. I treat this as a lower bound on what finding costs, for two reasons. The test hands the sampler a single region and only 8 samples, so on multi-site tasks it cannot separate a missed second site from a miswritten change (\cref{sec:write}), and a fuller oracle that supplied every region of the fix could rescue more. For E2B, moreover, the net gain at the reference site (+7 tasks) is as large as the net gain from selection on pool C (+8). I therefore do not rank finding below picking for E2B.

\subsection{Retrieval does not change outcomes detectably}
\label{sec:retrieval}

I tried two ways of supplying more context. The first gives the agent a BM25 locator as a tool. With it, E4B resolves 22 tasks instead of 24 (+4/$-$6, paired $p = 0.75$) and E2B resolves 12 instead of 8 (+5/$-$1, $p = 0.22$). Neither change is detectable at $n = 100$, and both lie within the run-to-run variation described in~\cref{sec:stats}.

The second adds graph context to the edit prompt: callers, callees (including calls through \texttt{self} and \texttt{super()}) and tests of the region, retrieved from my call graphs (\cref{app:graphs}). Compared with the agent-site runs on all 100 tasks, the share of correct first-round edits moves from 20.8\% to 20.0\% for E4B and from 11.2\% to 11.5\% for E2B.

The competition's own graphs exist only for its repositories, so I could not use them in these experiments, but a static audit of them (\cref{app:pool}) found omissions that my released graphs fill: calls of the form \texttt{self.m()} and \texttt{super().m()} are not recorded, async definitions are missing, and 41\% of the edges labelled ``calls'' are links from a class to its own members. Graph-guided localizers do report gains for larger models~\citep{ouyang2025repograph,chen2025locagent,jiang2025cosil}. On these libraries and with these models, the larger loss lies after localization.

\section{Pick: partly recoverable}
\label{sec:pick}

\subsection{Selection recovers tasks from either source of candidates}

\begin{table}[t]
\centering
\caption{Tasks picked / written, of 100, by candidate pool (CodeT selection; tests are those of the pool). Per-pool sign tests are in~\cref{tab:poolsfull,tab:poolssrc}.}
\label{tab:pools}
\small
\begin{tabularx}{\linewidth}{@{}Lccc@{}}
\toprule
Candidate pool & Mean candidates per task (E2B / E4B) & E2B & E4B\\
\midrule
Agent's patch & 1 & 8 / 8 & 23 / 23\\
+ 24 resampled edits (E4B: 28) & 17 / 26 & 14 / 19 & 26 / 31\\
Five agent runs' patches, no resampled edit & 3 / 4 & 16 / 17 & 29 / 33\\
A: 24--28 resampled edits + five agent runs & 19 / 29 & 18 / 24 & 29 / 35\\
B: A + 24 hypothesis-conditioned and reasoning edits, 32--34 tests & 40 / 51 & 15 / 28 & 30 / 37\\
B without other agent runs & 38 / 48 & 13 / 24 & 29 / 35\\
C: B + 8 whole-file edits & 46 & 16 / 31 & not run\\
\bottomrule
\end{tabularx}
\end{table}

\Cref{tab:pools} reports, for each pool, how many tasks have a correct candidate (written) and how many the CodeT rule picks. Adding the 24 resampled edits to the agent's patch takes E2B from 8 to 14 picked tasks and E4B from 23 to 26, with no task lost in either case. Pooling the patches of five agent runs, without any resampled edit, gives 16 and 29. Both sources together, pool A, give 18 and 29. Each of these gains is significant under the paired sign test ($p < 0.05$) except E4B's three tasks from resampled edits alone.

The two sources differ greatly in cost. Sampling 24 edits and 8 tests takes about 70\,s per task on E4B and 125\,s on E2B, whereas four additional agent runs take about 10 minutes. Resampling at the agent's edit site thus buys between half and three quarters of the gain of four more agent runs for a small fraction of their cost.

Pool B takes E4B from 23 to 30 tasks (+7/$-$0, $p = 0.016$), or to 29 without the patches of other agent runs. The four alternative rules reach between 26 and 30, and each of them loses three agent-solved tasks (\cref{app:runs}). The choice of CodeT for this run was recorded before any of its output existed (\cref{sec:rules}), but the result should not be read as an independent confirmation: pool B contains pool A, which had already reached 29, so it is a repeat on a larger pool.

\subsection{Larger pools raise what is written, not what is picked}
\label{sec:plateau}

\begin{figure}[t]
  \centering
  \includegraphics[width=\linewidth]{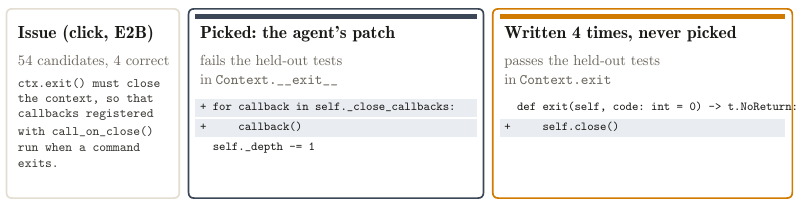}
  \caption{A written fix that no rule picks (E2B, click\_2680). None of the model's 32 reproduction tests is valid (fails on the original code and passes with a candidate that survives the checks), so CodeT keeps the agent's patch, which fails the held-out tests; none of the four alternative rules picks one of the 4 correct fixes either.}
  \label{fig:example}
\end{figure}

Growing the pool further shows where selection stops. From pool A to pool C, the number of tasks for which E2B has a correct candidate rises from 24 to 28 and then to 31. The number it picks does not follow: 18, 15 and then 16. The added correct fixes land on tasks where the model's tests cannot recognize them (\cref{fig:example}).

The cause is the tests rather than the rule. With 32 reproduction tests per task, E2B produces a valid test for only 27 of the 100 tasks; E4B, with 34 tests, does so for 48. \Cref{tab:misses} classifies every written task that CodeT fails to pick. In 13 of E2B's 15 misses and 6 of E4B's 7, the tests do not separate correct from incorrect candidates: either no test is valid, or the correct candidates pass none of the valid tests, or the winning group mixes correct and incorrect candidates (rows 1--3). The alternative rules do no better and pick at most 18 of E2B's 31 written tasks.

\begin{table}[t]
\centering
\caption{Why a written fix is not picked.}
\label{tab:misses}
\small
\begin{tabular}{@{}lcc@{}}
\toprule
Cause & E2B, pool C (15 misses) & E4B, pool B (7 misses)\\
\midrule
No valid test & 10 & 3\\
Correct candidates pass no valid test & 2 & 0\\
Winning group mixes correct and wrong candidates & 1 & 3\\
A group without a correct candidate scores higher & 1 & 1\\
Related-test check removes every correct candidate & 1 & 0\\
\bottomrule
\end{tabular}
\end{table}

Neither observation is new in kind. A gap between what sampling covers and what a selector picks has been reported repeatedly~\citep{brown2024monkeys,ehrlich2025codemonkeys,sunkaraneni2026amplification}, as has the weak discrimination of generated tests~\citep{jain2025r2egym}. What the table shows is that for E2B and E4B these effects already limit a pool of 50 candidates. \citet{stroebl2024limits} argue that verifier false positives cap resampling for weaker models; in~\cref{tab:misses} such false positives correspond to rows 3 and 4. For E2B the more common failure is more basic: there is no valid test at all. That is the gap that test generation from issues~\citep{mundler2024swtbench,ahmed2025otter} is meant to close.

The same pattern separates the two models on the easier tasks. On single-site fixes they differ in picking rather than in writing: E2B writes a correct fix for 26 of the 49 tasks and picks 13, while E4B writes 28 and picks 21.

\subsection{A learned selector over the same signals}
\label{sec:learned}

A natural objection is that CodeT is a fixed rule, and that a selector trained on graded candidates might use the same signals better. Since every candidate is graded, this is cheap to test. I fit a logistic regression on per-candidate features that are available at test time: whether the candidate applies, compiles and passes the related-test check; the share of valid reproduction tests it passes and whether any valid test exists; its CodeT group score, behavioural agreement and test score; the relative size of its identical-patch cluster; the share of previously passing related tests that still pass; the logarithm of the patch length; and the candidate's source. The selector picks the candidate with the highest predicted probability. It is trained on other tasks only, with 5-fold cross-validation grouped by task and repeated over 5 fold seeds. As a second check, I train on the other model's run and score this one. Both runs cover the same 100 tasks, so this second check tests transfer across candidate distributions, not across tasks, and it is not a clean held-out result.

\begin{table}[t]
\centering
\caption{A learned selector against CodeT (tasks picked, of 100). Cross-validation: 5 folds grouped by task, 5 fold seeds (range and mean). Other model: trained on the other model's candidates for the same 100 tasks.}
\label{tab:learned}
\small
\begin{tabular}{@{}lccccc@{}}
\toprule
Pool & Agent & CodeT & Learned, cross-validation & Learned, other model & Written\\
\midrule
E4B, pool B & 23 & 30 & 27--28 (mean 27.8) & 31 & 37\\
E2B, pool C & 8 & 16 & 19--20 (mean 19.2) & 19 & 31\\
\bottomrule
\end{tabular}
\end{table}

The learned selector is not reliably better than CodeT (\cref{tab:learned}). On E4B it is slightly worse: under cross-validation it picks 27--28 tasks against CodeT's 30, and the paired comparison for the first fold seed is +2/$-$4 ($p = 0.688$). On E2B it is slightly better, with 19--20 against 16 and +7/$-$4 ($p = 0.549$). Neither difference is significant. Trained on E2B's candidates, the selector picks 31 tasks on E4B, one more than CodeT; because training and test share the same 100 tasks, I do not read this as an improvement. Across CodeT and the learned variants, between 6 and 10 written tasks stay unpicked on E4B and between 11 and 15 on E2B.

Over these signals, then, the choice of rule matters less than the signals themselves, which agrees with the miss analysis of~\cref{tab:misses}. The evidence is limited: there are 100 tasks, about 80 of them available for training in each fold, and the candidate sources were themselves shaped on these tasks. The verifiers that help larger open models~\citep{pan2025swegym,jain2025r2egym} are trained on far more data and also read the agent's trajectory, which my selector does not.

\section{Write: the wall}
\label{sec:write}

\subsection{Multi-site fixes are rarely written}

For 63 of the 100 tasks with E4B and 69 with E2B, none of about 50 candidates passes the held-out tests. What distinguishes these tasks is the structure of their reference fix (\cref{fig:budget}). When the fix is a single changed block in one file, which is the case for 49 tasks, E4B writes a correct fix for 28 of them (57\%) and E2B for 26 (53\%). When the fix spans several blocks or files, in the other 51 tasks, E4B writes a correct fix for 9 (18\%) and E2B for 5 (10\%). Multi-site tasks account for 42 of E4B's 63 unwritten tasks and for 46 of E2B's 69. The agent on its own, which is free to edit anywhere, shows the same split: E4B's agent solves 18 single-site and 5 multi-site tasks, and E2B's solves 7 and 1.

The bootstrap intervals of~\cref{tab:ci} show that the split is not an accident of the task sample. E4B writes 57.1\% [42.9, 71.4] of the single-site tasks and 17.6\% [7.8, 29.2] of the multi-site tasks; the difference is between 21.7 and 56.5 points and excludes zero. The same holds for E2B, with 53.1\% [38.8, 67.4] against 9.8\% [2.1, 18.8] and a difference between 26.9 and 59.3 points. Splitting by the size of the reference fix instead of its structure gives the same picture (\cref{tab:structure}): the written share falls steeply from fixes of at most 10 changed lines to fixes of more than 40.

The direction of this effect is expected. It matches studies of multi-hunk repair with language models and coding agents~\citep{nashid2025multihunk,nashid2025agentic} and SWE-bench's observation that model patches are shorter and simpler than reference patches~\citep{jimenez2024swebench}. What these numbers add is its size for E2B and E4B, with every candidate graded.

\paragraph{Is the wall an artifact of single-region resampling?} Most resampled edits rewrite one region and so cannot produce most multi-site fixes. If the wall were only a product of that design, the agents' own patches should not show it. \Cref{tab:sitesplit} therefore splits the written share by the source of the candidates. The patches of the five agent runs can touch any file and any number of places, and they show the same split: E4B writes 25 of the 49 single-site tasks (51.0\%) against 8 of the 51 multi-site tasks (15.7\%), and E2B 15 of 49 (30.6\%) against 2 of 51 (3.9\%). The resampled edits alone give 26 of 49 (53.1\%) against 7 of 51 (13.7\%) for E4B and 23 of 49 (46.9\%) against 4 of 51 (7.8\%) for E2B.

Both kinds of multi-site task are rarely written. With all candidates, E4B writes 5 of the 26 tasks whose fix spans several files and 4 of the 25 whose fix has several blocks in one file; E2B writes 4 of 26 and 1 of 25. The split also survives on the 55 tasks whose statement was not flagged for leaking part of the fix (\cref{app:runs}): 16 of 30 (53.3\%) against 4 of 25 (16.0\%) for E4B, and 15 of 30 (50.0\%) against 1 of 25 (4.0\%) for E2B.

The wall is therefore not only a product of how I sample. Two cautions remain. The agent patches amount to just five attempts per task, and the counts in the individual cells are small.

\begin{table}[tb]
\centering
\caption{Written share by reference-fix structure and candidate source (E4B pool B, E2B pool C): tasks with at least one correct candidate from that source. Agent runs: the patches of the five agent runs, unconstrained in files and places. Resampled: ERS's edits only. Not leak-flagged: the 55 tasks whose statement has no leak flag, all candidates.}
\label{tab:sitesplit}
\small
\begin{tabular}{@{}llcccc@{}}
\toprule
Model & Candidates & Single-site & Multi-site & Multi-file & One file, several blocks\\
\midrule
E4B & all & 28/49 (57.1\%) & 9/51 (17.6\%) & 5/26 & 4/25\\
    & five agent runs & 25/49 (51.0\%) & 8/51 (15.7\%) & 5/26 & 3/25\\
    & resampled edits & 26/49 (53.1\%) & 7/51 (13.7\%) & 4/26 & 3/25\\
    & all, not leak-flagged & 16/30 (53.3\%) & 4/25 (16.0\%) & 1/15 & 3/10\\
\midrule
E2B & all & 26/49 (53.1\%) & 5/51 (9.8\%) & 4/26 & 1/25\\
    & five agent runs & 15/49 (30.6\%) & 2/51 (3.9\%) & 2/26 & 0/25\\
    & resampled edits & 23/49 (46.9\%) & 4/51 (7.8\%) & 3/26 & 1/25\\
    & all, not leak-flagged & 15/30 (50.0\%) & 1/25 (4.0\%) & 1/15 & 0/10\\
\bottomrule
\end{tabular}
\end{table}

\begin{table}[t]
\centering
\caption{95\% bootstrap intervals (10,000 resamples of the 100 test tasks) for the budget cells of~\cref{fig:budget} and the written shares by fix structure. Task resampling only; run-to-run variation is not included.}
\label{tab:ci}
\small
\begin{tabular}{@{}lcc@{}}
\toprule
 & E4B (pool B) & E2B (pool C)\\
\midrule
Solved by the agent & 23 [15, 32] & 8 [3, 14]\\
Added by selection & 7 [3, 12] & 8 [2, 14]\\
Written, not picked & 7 [3, 12] & 15 [8, 22]\\
Unwritten & 63 [53, 72] & 69 [60, 78]\\
\midrule
Written, single-site (\%) & 57.1 [42.9, 71.4] & 53.1 [38.8, 67.4]\\
Written, multi-site (\%) & 17.6 [7.8, 29.2] & 9.8 [2.1, 18.8]\\
Difference (points) & [21.7, 56.5] & [26.9, 59.3]\\
\bottomrule
\end{tabular}
\end{table}

\begin{table}[t]
\centering
\caption{Budget by the structure of the reference fix (E4B pool B, E2B pool C). Agent: solved by the agent; +sel.: added by selection (net); missed: written, not picked; unwritten: no correct candidate. Changed lines: lines added plus lines removed in the reference fix.}
\label{tab:structure}
\small
\begin{tabular}{@{}llcccccc@{}}
\toprule
Model & Reference fix & Tasks & Agent & +sel. & Missed & Unwritten & Written \%\\
\midrule
E4B & single-site & 49 & 18 & 3 & 7 & 21 & 57\\
    & multi-site & 51 & 5 & 4 & 0 & 42 & 18\\
    & at most 10 changed lines & 41 & 17 & 4 & 6 & 14 & 66\\
    & 11--40 changed lines & 33 & 4 & 2 & 1 & 26 & 21\\
    & more than 40 changed lines & 26 & 2 & 1 & 0 & 23 & 12\\
\midrule
E2B & single-site & 49 & 7 & 6 & 13 & 23 & 53\\
    & multi-site & 51 & 1 & 2 & 2 & 46 & 10\\
    & at most 10 changed lines & 41 & 7 & 6 & 11 & 17 & 59\\
    & 11--40 changed lines & 33 & 0 & 1 & 4 & 28 & 15\\
    & more than 40 changed lines & 26 & 1 & 1 & 0 & 24 & 8\\
\bottomrule
\end{tabular}
\end{table}

\subsection{The split recurs on 344 further tasks}
\label{sec:replication}

The candidate sources and selection rules were developed on the test split, so I repeated the measurement on the 344 training tasks, which played no part in that development. With 24 reasoning-enabled samples at one region of the reference fix, E4B writes a correct edit for 86 of the 139 single-site tasks (62\%) and for 35 of the 205 multi-site tasks (17\%). By size of the reference fix, it writes 86 of 145 tasks with at most 10 changed lines (59\%), 28 of 124 with 11--40 changed lines (23\%) and 7 of 75 with more than 40 (9\%).

This replication has the same limitation as the reference-site test of~\cref{sec:refsite}. Each sampled edit rewrites one region, so on multi-site tasks it does not separate a missed site from a miswritten coordinated change. The agents' own patches are free of that restriction and show the same split on the test tasks (\cref{tab:sitesplit}), but they are only five attempts per task.

\subsection{Other ways of sampling change little}

Three variations of the sampler leave the picture unchanged. Revising an edit in the light of its failing test output succeeds less often than drawing a fresh sample: in E4B's agent-site run, 17.1\% of the revised edits are correct against 19.6\% of the fresh second-round edits. This is in line with the finding that self-repair often gains little for larger models once its cost is counted~\citep{olausson2024selfrepair}. Enabling reasoning helps somewhat, raising the share of correct edits from 20.2\% to 23.2\% (the two base reruns of~\cref{tab:ft}); for comparison, the base shares without reasoning differ by about one point across runs and edit rounds (19.6--20.8\%). Finally, whole-file edits that are shown the output of the issue's example on the current code (pool C) add three written tasks for E2B, from 28 to 31, and one picked task, from 15 to 16.

\section{Fine-tuning does not move the wall}
\label{sec:ft}

If the base model cannot write the fix, a natural next step is to train it on fixes. I tested three inexpensive variants of this idea on E4B. None of them helped, and the way they failed is informative.

\subsection{Setup}

I trained LoRA adapters~\citep{hu2021lora} of rank 16 on the dequantized E4B weights and served them on the competition's 4-bit QAT checkpoint. The SFT arms use a learning rate of $10^{-4}$ for two epochs; the DPO arm uses $\beta = 0.1$ for three epochs. Each arm is compared, task by task, with a base run that uses the same regions, prompts and sampling settings (8 samples for each of the 100 test tasks). Training data come only from the 344 training tasks and from built snapshots outside the test split. A guard removes the test tasks and 8 training tasks whose issue text also occurs in a test task. The arms are as follows.
\begin{itemize}
  \item \textbf{SFT on reference fixes.} One pair of edit prompt and reference SEARCH/REPLACE edit for each built non-test task whose reference hunks all fall inside one region. This gives 427 edits that fit in 4,096 tokens.
  \item \textbf{SFT on the model's own correct edits} (self-distillation, in the spirit of STaR~\citep{zelikman2022star}). The targets are edits that the base model produced itself and that the grader verified as correct, drawn from 24 reasoning-enabled samples per training task at the reference region. This gives 481 examples, at most 6 per task. I trained one adapter with the reasoning stripped from the targets and one with the reasoning kept.
  \item \textbf{DPO on the model's own graded edits}~\citep{rafailov2023dpo}. Each pair consists of a correct and an incorrect edit of the same prompt, for 186 pairs, at most 4 per task.
\end{itemize}
The training prompts are byte-identical to the ERS edit prompt, so each adapter is trained on exactly the input it later receives. I did not fine-tune E2B. \Cref{app:ft} and~\cref{tab:hparams} give the full settings.

\subsection{Results}

No arm raises the correctness of edits beyond noise, and SFT on reference fixes lowers it (\cref{tab:ft}). With that adapter the share of correct edits falls from 20.2\% to 13.2\%, and 18 tasks get worse against 2 that improve. Self-distillation without reasoning is also slightly negative, while self-distillation with reasoning and DPO are indistinguishable from their base runs. DPO does learn its training objective, since its accuracy on held-out preference pairs rises from 0.53 to 0.68, but this does not translate into more correct edits. As recorded in the recipe, the DPO adapter that was served is the one after the last epoch, not the one with the best held-out accuracy (\cref{app:ft}).

\begin{table}[t]
\centering
\caption{Fine-tuning arms on E4B, base $\to$ adapter (reasoning off in rows 1--2, on in rows 3--4). Own edits: the base model's grader-verified correct edits. Correct edits: share of sampled edits that are correct. Better/worse: tasks whose share of correct edits rises/falls (sign test). Written: tasks with a correct edit among the 8 samples; CodeT: tasks picked among the agent's patch and the 8 edits. Usable: the edit parses, applies and changes the region.}
\label{tab:ft}
\footnotesize
\begin{tabularx}{\linewidth}{@{}Lccccc@{}}
\toprule
Arm (training data) & Correct edits & Better / worse ($p$) & Usable & CodeT & Written\\
\midrule
SFT on reference fixes (427 edits) & 20.2\% $\to$ 13.2\% & 2 / 18 ($<$0.001) & 92\% $\to$ 81\% & 26 $\to$ 23 & 27 $\to$ 22\\
SFT on own correct edits, reasoning stripped (481) & 20.2\% $\to$ 18.0\% & 4 / 13 (0.049) & 92\% $\to$ 88\% & 26 $\to$ 26 & 27 $\to$ 24\\
SFT on own correct edits with reasoning (481) & 23.2\% $\to$ 23.8\% & 7 / 5 (0.774) & 96\% $\to$ 96\% & 26 $\to$ 27 & 30 $\to$ 29\\
DPO on own graded edits (186 pairs) & 23.2\% $\to$ 23.4\% & 6 / 6 (1.000) & 96\% $\to$ 96\% & 26 $\to$ 26 & 30 $\to$ 27\\
\bottomrule
\end{tabularx}
\end{table}

\subsection{Mechanism: adapters learn the shape of their targets}

\Cref{tab:ftmech} shows what the adapters learned instead: the size and shape of their training targets. The reference edits are larger than the base model's own correct edits, with a median of 5 changed lines against 2. The adapter trained on them produces larger edits, and its failed edits more often introduce names that do not appear anywhere in the prompt (68\% of failed edits, up from 62\%). In other words, it imitates maintainer-sized fixes that rely on context the model cannot see. The model's own correct edits are tiny, with a median of 2 lines, and the adapter trained on them without reasoning under-edits: the share of edits that change only one or two lines rises from 40\% to 51\%. Keeping the reasoning in the targets removes this effect.

Two simpler explanations can be ruled out. The adapters do not collapse onto a few outputs: the base model produces 5.55 distinct edits per task, and the two SFT arms without reasoning produce 5.64 and 5.52. Nor is capacity the limit, since a deliberately overfit adapter reproduces its training edits (\cref{sec:sanity}).

The regime I tested is narrow. It consists of a few hundred edit-level examples, trained at reference regions and evaluated at the agent's sites. Fine-tuning at the scale of thousands of trajectories does lift larger models~\citep{pan2025swegym}. LoRA is also known to learn less than full fine-tuning on code~\citep{biderman2024lora}, and preference learning on execution-verified pairs has helped larger models~\citep{zhang2025codedpo}. I tested neither full fine-tuning nor larger preference sets.

\begin{table}[t]
\centering
\caption{What fine-tuning changes about the edits (E4B, 100 test tasks, 8 first-round edits per task). Size: changed lines (per changed block, the larger of lines removed and added). New name: the edit introduces an identifier absent from the prompt. Distinct per task: distinct edits among the 8 samples.}
\label{tab:ftmech}
\footnotesize
\begin{tabularx}{\linewidth}{@{}Lcccccc@{}}
\toprule
Run & Usable & Distinct & Median & Edits of & Failed edits & Correct\\
 & \% & per task & size & 1--2 lines \% & new name \% & \%\\
\midrule
Base, no reasoning & 92.4 & 5.55 & 3 & 40.1 & 62.4 & 20.2\\
SFT on reference fixes & 80.9 & 5.64 & 4 & 35.9 & 68.4 & 13.2\\
SFT on own edits, reasoning stripped & 87.8 & 5.52 & 2 & 50.7 & 45.7 & 18.0\\
Base, with reasoning & 95.6 & 5.00 & 3 & 49.0 & 49.4 & 23.2\\
SFT on own edits with reasoning & 96.4 & 5.00 & 3 & 48.4 & 50.9 & 23.8\\
DPO on own graded edits & 95.9 & 5.08 & 3 & 47.2 & 50.0 & 23.4\\
\midrule
\multicolumn{7}{@{}l}{Training targets: reference fixes median 5 lines (31.8\% of 1--2 lines); own correct edits median 2 (50.9\%).}\\
\bottomrule
\end{tabularx}
\end{table}

\subsection{A train/serve check worth copying}
\label{sec:sanity}

One defect in my own pipeline is worth reporting, because it is easy to introduce and gives no sign of itself. Gemma~4 has 35 sliding-window attention layers; Gemma~2 and~3 interleave such layers with global ones in the same way~\citep{gemmateam2024gemma2,gemmateam2025gemma3}. My first trainer registered a custom attention function with transformers~5.13.1~\citep{wolf2020transformers} but did not register a mask builder. The library then passed no window mask, so the sliding-window layers attended to the full sequence during training while the served model applies the window. Training ran without error, but the adapters were fitted to a different network from the one that was served. Per-token log-likelihoods differed by up to 0.48 nats between the training forward pass and the served model.

Two cheap checks catch this class of error. The first compares log-likelihoods from the training forward pass and from the served model on identical token ids; after the fix they agree within 0.001 for the base model and for every adapter. The second overfits a small adapter on purpose, here on 52 short edits for 8 epochs, and verifies that the served adapter reproduces its training edits; it does so in 90\% of samples, against 15\% for the base model. Every fine-tuning number in this paper comes from the fixed pipeline, and the adapters trained before the fix were discarded (\cref{app:audit}).

\section{Discussion}
\label{sec:discussion}

\paragraph{What the budget says.} For Gemma~4 E2B and E4B on libraries of this size, most tasks are lost because no candidate is correct, and that loss is concentrated on fixes that span several places. Finding the code costs fewer tasks than writing, as far as a one-region test can tell. For E4B it also costs fewer than picking; for E2B the two are of similar size. Picking is partly recoverable at low cost: a minute or two of resampling per task returns 3--6 tasks, and adding four more agent runs returns 6--10. Beyond that, selection is bounded by the tests the model can write. A few hundred fine-tuning examples do not change the writing loss for E4B.

\paragraph{What it suggests for building small agents.} Read as a priority list, the budget puts cheap resampling and selection before new navigation tools, with the caveat that for E2B the two are worth similar amounts. It also points at test writing. E2B already writes nearly as many single-site fixes as E4B, 26 against 28, and then loses half of them at the pick because it has no valid test to recognize them. Better reproduction tests would convert existing candidates into solved tasks without any change to the edit model. Multi-site fixes are where a stronger intervention is needed, whether through training at a larger scale, a scaffold that plans and coordinates several edits, or graph tools that expose the other sites. Much recent work targets navigation and localization~\citep{ouyang2025repograph,chen2025locagent,bellam2026structural}. For agents of this size on libraries like these, the budget suggests giving selection and test writing at least as much weight.

\paragraph{What may transfer.} The method transfers more readily than the numbers. An error budget needs only a grader and stored candidates, and ERS needs only an agent's patch. Several of the failure modes in~\cref{tab:soundness} can affect any evaluation that rebuilds environments offline from wheels. The multi-site split was replicated within E4B on 344 tasks that were not used for development, but those tasks come from the same libraries and were sampled with the same one-region sampler. I have not tested other libraries, other model families or repositories of the size the competition uses, and the ordering of the three terms could differ there (\cref{sec:limitations}).

\section{Limitations}
\label{sec:limitations}

\paragraph{Scope of the tasks.} The tasks are in Python and come from 15 popular, small and mid-sized libraries, with a median of 31.5 source files against 506 for the competition's public tasks. Gemma~4 may have seen these libraries and their fixes, a known risk for public repositories~\citep{liang2025illusion,badertdinov2025swerebench}. The result on finding is a statement about libraries of this size. It does not show that navigation is cheap on large repositories.

\paragraph{Models.} I study two models of one family and make no claim about other families or sizes.

\paragraph{Single runs.} Each ERS pool and each fine-tuning arm was run once, and only two agent configurations per model were repeated. Identical agent runs at $n = 100$ differ by several tasks (\cref{sec:stats}). Pool B contains pool A, so E4B's pool-B result is a repeat on a larger pool and not an independent confirmation. The bootstrap intervals of~\cref{tab:ci} reflect task sampling only, and at $n = 100$ the budget cells are wide; the interval for E4B's 7 tasks added by selection is [3, 12].

\paragraph{The reference-location test supplies one region.} On multi-site tasks it does not separate a missed site from a miswritten change (\cref{sec:refsite,sec:replication}). The cost of finding is measured as the rescue obtained from one region, not from a full oracle localization.

\paragraph{``Unwritten'' is an upper bound on the writing loss.} It means that no fix passes among about 50 candidates from these particular sources. The count fell from 76 to 69 as E2B's pool grew, and about half of the unwritten tasks were sampled away from the reference fix (\cref{tab:site}).

\paragraph{Correctness is test-based.} Passing the held-out tests is my only notion of a correct patch, with the plausible-patch caveat known from APR~\citep{qi2015plausibility,smith2015cure} and from SWE-bench~\citep{yu2025utboost,wang2025solved}. Some tasks may also be unsolvable from their statement, since the statements were not audited.

\paragraph{Flaky grading.} A task counts as written if any one of about 50 candidates passes, so a single flaky pass~\citep{luo2014flaky} can create a falsely written task. One task and one distinct patch received both verdicts in repeated grading. I did not re-grade the written tasks that rest on a single passing candidate.

\paragraph{Development on the test split.} Candidate sources and selection rules were developed against graded outcomes on the same 100 tasks. Only CodeT on E4B's pool B was fixed in advance, and the 344-task replication (\cref{sec:replication}) is the only check on tasks that were not used for development.

\paragraph{Leakage.} Selection gains are larger where the statement names code that the fix introduces. On pool A, E2B gains 6 tasks on the 45 flagged tasks and 4 on the other 55.

\paragraph{Fine-tuning regime.} The fine-tuning study covers a few hundred edit-level examples on one model. Trajectory-level training and larger datasets were not tested.

\section{Data and code availability}
\label{sec:availability}

\begin{itemize}
  \item \textbf{Code, paper source and project site} (GitHub), with the scripts behind every table:\\
  {\small\url{https://github.com/harshpatel1692/gemma4-editwall}}
  \item \textbf{Dataset} (Hugging Face, as Parquet and as raw files): the tasks, verification reports, call graphs, agent patches, every candidate with its test-time signals and grade (38,141 candidate records, 13,829 distinct graded patches), the training data, the fine-tuning recipe and the dated experiment log:\\
  {\small\url{https://huggingface.co/datasets/harshpatel2898/sound-swe-tasks}}
  \item \textbf{Repository snapshots} of the 444 tasks (Hugging Face):\\
  {\small\url{https://huggingface.co/datasets/harshpatel2898/sound-swe-tasks-snapshots}}
  \item \textbf{Kaggle copies} of both datasets, with identical raw files; this is the version cited in the competition:\\
  {\small\url{https://www.kaggle.com/datasets/harshpatel1692/sound-swe-tasks-small-agents}}\\
  {\small\url{https://www.kaggle.com/datasets/harshpatel1692/sound-swe-tasks-snapshots}}
  \item \textbf{LoRA adapters} (Hugging Face): \texttt{gemma-4-e4b-edit-lora-gold-sft} and the corresponding \texttt{-selfdistill}, \texttt{-selfdistill-think}, \texttt{-dpo} and \texttt{-overfit-sanity} adapters:\\
  {\small\url{https://huggingface.co/harshpatel2898}}
  \item \textbf{CPU reproduction notebook} (Kaggle), which recomputes the budget and the tables from the dataset:\\
  {\footnotesize\url{https://www.kaggle.com/code/harshpatel1692/fail-at-the-edit-not-the-search-reproduction}}
  \item \textbf{Interactive walkthrough}: {\small\url{https://gemma4-editwall.harshpatel.live}}
\end{itemize}
Three groups of numbers cannot be recomputed from the released files alone, and ship as result files together with the scripts that produced them: those that need the competition's data (the public-task funnel and the graph audit), those that need the snapshots (repository sizes and where failed patches land) and those that need a GPU (the train/serve check, the overfit test and the DPO pair accuracy). Code and results are released under Apache-2.0; task texts and snapshots keep the licenses of their repositories (\cref{app:pool}). No competition data is redistributed. A script in the repository checks the numbers stated in this paper against the result files.

\section*{Acknowledgements}
I thank Kaggle and the Gemma team for organizing the Gemma 4 Developer Agent competition and for its evaluation kit. I also thank the maintainers and contributors of the upstream repositories whose pull requests make up the task pool, and those of the public Budget-Fit agent configuration I build on. A shorter version of this work received the \href{https://www.kaggle.com/competitions/gemma-4-developer-agent-paper/hackathon-winners}{Overall Best Paper award} in the Gemma 4 Developer Agent paper track on Kaggle (2026).

\bibliographystyle{plainnat}
\bibliography{references}

\clearpage
\appendix

\section{Task pool, soundness and the competition's code graphs}
\label{app:pool}

\subsection{Pool funnel per repository}

\Cref{tab:funnel} lists the funnel per repository and~\cref{tab:goldfail} why the reference fix still fails after repair. ``Kept, first pass'' is the first verification; ``kept'' is after the automatic repair pass (missing build backends and dependencies supplied as wheels, then re-verification). The repository encode/httpcore kept no task, so the pool covers 15 libraries.

\begin{table}[H]
\centering
\caption{Pool funnel (16 repositories). Passes w/o fix: passes with an empty patch; fix fails: fails with the reference fix (after repair).}
\label{tab:funnel}
\small
\resizebox{\linewidth}{!}{%
\begin{tabular}{@{}lrrrrrrl@{}}
\toprule
Repository & Mined & Built & Kept, first pass & Kept & Passes w/o fix & Fix fails & License\\
\midrule
Textualize/textual & 604 & 120 & 19 & 19 & 5 & 96 & MIT\\
agronholm/anyio & 207 & 190 & 1 & 3 & 0 & 187 & MIT\\
encode/httpcore & 23 & 7 & 0 & 0 & 0 & 7 & --\\
encode/starlette & 237 & 176 & 6 & 6 & 2 & 168 & BSD-3-Clause\\
executablebooks/markdown-it-py & 16 & 10 & 7 & 7 & 0 & 3 & MIT\\
fastapi/typer & 70 & 60 & 32 & 32 & 1 & 27 & MIT\\
hynek/structlog & 70 & 54 & 15 & 20 & 5 & 29 & MIT or Apache-2.0\\
jd/tenacity & 48 & 42 & 9 & 34 & 8 & 0 & Apache-2.0\\
marshmallow-code/marshmallow & 74 & 63 & 31 & 36 & 22 & 5 & MIT\\
pallets/click & 158 & 137 & 103 & 104 & 12 & 21 & BSD-3-Clause\\
pallets/jinja & 25 & 12 & 9 & 9 & 1 & 2 & BSD-3-Clause\\
pallets/werkzeug & 140 & 88 & 46 & 46 & 13 & 29 & BSD-3-Clause\\
pygments/pygments & 30 & 20 & 16 & 16 & 3 & 1 & BSD-2-Clause\\
python-attrs/attrs & 83 & 53 & 36 & 36 & 9 & 8 & MIT\\
python-jsonschema/jsonschema & 11 & 6 & 3 & 3 & 1 & 2 & MIT\\
python-poetry/tomlkit & 127 & 104 & 73 & 73 & 8 & 23 & MIT\\
\midrule
Total & 1923 & 1142 & 406 & 444 & 90 & 608 & \\
\bottomrule
\end{tabular}}
\end{table}

\begin{table}[H]
\centering
\caption{Why the reference fix still fails after repair (608 snapshots).}
\label{tab:goldfail}
\small
\begin{tabular}{@{}lr@{}}
\toprule
Cause & Snapshots\\
\midrule
async plugin disabled by the grader (\texttt{-p no:anyio}) & 326\\
other & 67\\
fixture / plugin missing & 54\\
assertion failure (behaviour differs) & 43\\
missing module & 37\\
no tests collected & 29\\
missing repository file / submodule & 27\\
dependency version drift (import, attribute or type errors) & 15\\
test timeout & 10\\
\bottomrule
\end{tabular}
\end{table}

\subsection{Soundness funnel on the competition's public tasks}

\Cref{tab:public} repeats the verification on the competition's 129 public tasks, changing one input at a time. With a stale unpacked-wheel cache reused from another wheel directory, 39 tasks verify; with the public wheels and a fresh cache, 12 (36 pass with an empty patch because the repository's own released package shadows the editable workspace); with per-repository wheels (own distribution removed, test extras added), 93; a targeted repair of 25 remaining failures adds 11, for 104 Docker-sound tasks. Under the starter notebook's subprocess backend 101 tasks are sound, 97 of them in both sets.

\begin{table}[H]
\centering
\caption{Soundness funnel, 129 public tasks (Docker backend unless noted). V4 counts are out of the 25 tasks it repaired.}
\label{tab:public}
\small
\begin{tabularx}{\linewidth}{@{}lLccc@{}}
\toprule
Stage & Change & Kept & Fix fails & Passes w/o fix\\
\midrule
V1 & public wheels; name-keyed unpacked-wheel cache reused from another wheel directory & 39 & 86 & 4\\
V2 & public wheels, fresh cache; the repository's own released package shadows the editable workspace & 12 & 81 & 36\\
V3 & per-repository wheels: own distribution removed, test extras added & 93 & 34 & 2\\
V4 & targeted repair of the 25 remaining verification failures (python-multipart; Flask/Werkzeug pins) & +11 of 25 & 14 & 0\\
\midrule
\multicolumn{5}{@{}l}{Final: Docker-sound 104; subprocess-sound 101; in both 97.}\\
\bottomrule
\end{tabularx}
\end{table}

\subsection{Audit of the competition's code graphs and embeddings}

I audited the code graphs and embeddings the competition ships for its 129 public tasks (127 distinct graph files) against a reference model of each repository built from its abstract syntax tree (AST). Findings:
\begin{itemize}
  \item \textbf{Edge direction carries no information.} Every edge record is stored in both directions (reciprocity 1.000 in every graph), so callers and callees cannot be told apart.
  \item \textbf{Method calls through \texttt{self} and \texttt{super()} are absent.} Of 10,857 reference call edges of the form \texttt{self.m()} or \texttt{cls.m()} and 2,017 of the form \texttt{super().m()}, none is linked (recall 0.0\%). Bare-name calls are linked at 71.8\% (91.7\% when both endpoints are graph nodes); module-qualified calls at 100.0\%.
  \item \textbf{Async definitions are absent.} None of the 49,059 async definitions has a header-verified node; of the 531 definitions changed by the public tasks' reference fixes, 59 are async and none is in the graph.
  \item \textbf{``Calls'' edges are mostly not calls.} Of 125,085 undirected ``calls'' pairs between non-test definitions, 41.4\% link a class to its own member, 9.0\% a class to a base class, and 46.2\% correspond to a resolved call.
  \item \textbf{Localization.} For function-level localization of the reference fix, BM25 finds a changed definition in the top 1/5/10 for 40/76/89 of 129 tasks; appending graph neighbours of the top-5 BM25 seeds gives 40/76/89 (+6/$-$6 tasks at 10); the same with my AST call graph gives 40/76/90.
  \item \textbf{Embeddings.} Within a file, the median pairwise cosine similarity of embedding vectors is 0.850 (0.023 after mean-centring), and 15.8\% of vectors are exact duplicates beyond the first of their group. Using one changed definition as the query, another changed definition is in the embedding top-10 for 21 of 52 tasks, against 34 for the 10 nearest definitions in the same file and 38 for BM25.
\end{itemize}

\section{Released call graphs}
\label{app:graphs}

For the 444 pool tasks, I release typed, directed call graphs built from the AST of each snapshot: 823,800 nodes (38,876 async definitions), 583,335 call edges, 473,092 containment edges and 76,755 inheritance edges. Call edges are typed by how the callee is resolved: bare names 338,983, \texttt{self.}/\texttt{cls.} 104,758, \texttt{super()} 15,653, class attributes 14,753 and module-qualified 109,188. Calls through \texttt{self} and \texttt{super()} are 20.6\% of all call edges, the share missing from the competition's graphs. The graph-context experiment of~\cref{sec:retrieval} uses these graphs.

\section{ERS prompts and candidate labels}
\label{app:prompts}

All prompts are system prompts sent with the issue text, the file's imports and the region (path, line range and code). Reasoning-enabled sampling prefixes the system prompt with Gemma 4's thinking token \texttt{<|think|>}.

\paragraph{Edit prompt.}
\begin{Verbatim}[breaklines,breakanywhere,fontsize=\small]
You are an expert Python developer fixing a GitHub issue. You are shown the code region that must change. Reply with one or more SEARCH/REPLACE edits and nothing else, in exactly this format:
<<<<<<< SEARCH
<lines copied exactly from the region>
=======
<replacement lines>
>>>>>>> REPLACE
Each SEARCH block must copy contiguous lines of the region verbatim, including indentation, and be just long enough to be unique. Make the smallest change that fixes the issue.
\end{Verbatim}

\paragraph{Revision prompt} (the edit prompt, followed by):
\begin{Verbatim}[breaklines,breakanywhere,fontsize=\small]
You are also shown a previous attempt and the test output after applying it; the attempt is wrong or incomplete. Write corrected edits against the ORIGINAL region.
\end{Verbatim}

\paragraph{Reproduction-test prompt.}
\begin{Verbatim}[breaklines,breakanywhere,fontsize=\small]
You are an expert Python developer. Write a minimal pytest test file that reproduces the GitHub issue. Import the REAL code under test from its package (import path given) and call it; never mock, copy or re-implement the code under test. The test must fail on the current code with an assertion error and pass once the issue is fixed. No network, no new dependencies. Answer with ONE ```python code block.
\end{Verbatim}

\paragraph{Hypothesis prompt} (pool B; each hypothesis is then appended to the edit request as ``Root cause to fix (hypothesis): \ldots''):
\begin{Verbatim}[breaklines,breakanywhere,fontsize=\small]
You are an expert Python developer diagnosing a GitHub issue. List {k} DISTINCT, specific root-cause hypotheses for why the shown code region produces the issue. Each hypothesis is one line, names the exact condition, branch or expression to change and how. Number them 1..{k}. No code.
\end{Verbatim}

\paragraph{Pass-then-invert tests} (pool B). First:
\begin{Verbatim}[breaklines,breakanywhere,fontsize=\small]
You are an expert Python developer. Write a minimal pytest test file that reproduces the scenario in the GitHub issue and PASSES on the CURRENT code by asserting the current (buggy) behaviour exactly as the code behaves now. Import the REAL code under test from its package (import path given) and call it; never mock, copy or re-implement it. No network, no new dependencies. Answer with ONE ```python code block.
\end{Verbatim}
then, in the same conversation:
\begin{Verbatim}[breaklines,breakanywhere,fontsize=\small]
Now change ONLY the assertion(s) so the test checks the CORRECT behaviour the issue asks for: it must fail on the current code and pass once the issue is fixed. Keep everything else identical. Answer with the full test file in ONE ```python code block.
\end{Verbatim}

\paragraph{Whole-file edit prompt} (pool C; the user message adds the output of the issue's example run on the current code when available, and the file or, for long files, its imports, definition signatures and the lines around the agent's region):
\begin{Verbatim}[breaklines,breakanywhere,fontsize=\small]
You are an expert Python developer fixing a GitHub issue. You see the file to change (or the relevant parts of it) and, when available, what actually happens when the issue's example is run on the current code. Find the root cause and make the smallest correct change; the fix may need more than one place in this file (e.g. an import and a function). Reply with one or more SEARCH/REPLACE edits and nothing else, in exactly this format:
<<<<<<< SEARCH
<lines copied exactly from the file>
=======
<replacement lines>
>>>>>>> REPLACE
Each SEARCH block must copy contiguous lines of the file verbatim, including indentation, and be unique.
\end{Verbatim}

\paragraph{Candidate labels.} Inside a released selection record: \texttt{agent} = the agent's own patch; \texttt{a\_*} = the patch of another agent run; \texttt{ers*}, \texttt{m*}, \texttt{r*} = first-round, fresh and revised resampled edits; \texttt{t*}, \texttt{h*}, \texttt{p*}, \texttt{f*} = reasoning, hypothesis-conditioned, plain (pool B) and whole-file edits.

\paragraph{Run names.} Pool A: \texttt{ers\_e2b\_v4}, \texttt{ers\_e4b\_v4}; pool B: \texttt{ers\_e2b\_v6}, \texttt{ers\_e4b\_v6}; pool C: \texttt{ers\_e2b\_v7}; agent's site vs.\ reference site: \texttt{ers\_*\_agent}, \texttt{ers\_*\_gold}; graph context: \texttt{ers\_*\_graph}; fine-tuning arms and their base runs: \texttt{ers\_e4b\_ft\_*}; the 344 training tasks: \texttt{ers\_e4b\_selfgen}, \texttt{ers\_e4b\_selfgen2}.

\section{Per-run tables}
\label{app:runs}

\subsection{Agent runs}

\begin{table}[H]
\centering
\caption{Agent runs on the 100 test tasks (one 24\,GB GPU, vLLM 0.19.1 with the scorer's flags). Outcome columns count tasks; paired columns compare with the same model's baseline.}
\label{tab:agentruns}
\footnotesize
\setlength{\tabcolsep}{5pt}
\begin{tabular}{@{}llcccccccc@{}}
\toprule
Run & Configuration & Resolved & \shortstack{Patch\\fails} & \shortstack{Empty\\patch} & \shortstack{Context\\overflow} & \shortstack{Time\\limit} & \shortstack{Only base /\\only run} & $p$ & \shortstack{Median\\calls}\\
\midrule
e2b\_bf & baseline & 8 & 60 & 14 & 17 & 1 & -- & -- & 7\\
e2b\_loc & + BM25 locator & 12 & 46 & 12 & 29 & 1 & 1 / 5 & 0.22 & 8\\
e2b\_nothink & reasoning off & 7 & 28 & 31 & 24 & 0 & 4 / 3 & 1.00 & 8\\
e2b\_t1 & temperature 1.0 & 11 & 61 & 19 & 1 & 1 & 3 / 6 & 0.51 & 8\\
e2b\_long & 2$\times$ budget & 12 & 51 & 13 & 22 & 0 & 0 / 4 & 0.12 & 8\\
e4b\_bf & baseline & 24 & 55 & 7 & 10 & 0 & -- & -- & 11\\
e4b\_loc & + BM25 locator & 22 & 58 & 4 & 11 & 5 & 6 / 4 & 0.75 & 12\\
e4b\_nothink & reasoning off & 19 & 61 & 7 & 7 & 5 & 9 / 4 & 0.27 & 14\\
e4b\_t1 & temperature 1.0 & 28 & 61 & 5 & 4 & 0 & 5 / 9 & 0.42 & 10\\
e4b\_long & 2$\times$ budget & 27 & 52 & 8 & 12 & 0 & 5 / 8 & 0.58 & 12\\
\bottomrule
\end{tabular}
\end{table}

The doubled budget is 16 minutes and 56 tool calls. Across the five configurations, E2B resolves 17 distinct tasks and E4B 34. Repeat runs with identical settings resolve: E4B baseline 24 and 20, E4B at temperature 1.0 28 and 19; E2B baseline 8 and 13, E2B at temperature 1.0 11 and 11.

\subsection{Candidate pools with sign tests}

\begin{table}[H]
\centering
\caption{Error budget per pool (CodeT, with the tests of the pool). Cands: mean candidates per task. $\pm$ ($p$): tasks gained/lost against the agent's patch and the sign-test $p$. Tests: reproduction tests per task. Valid: tasks with at least one valid test.}
\label{tab:poolsfull}
\small
\begin{tabular}{@{}llcccccccc@{}}
\toprule
Model & Pool & Cands & Agent & Picked & $\pm$ ($p$) & Written & Unwritten & Tests & Valid\\
\midrule
E2B & A & 19.1 & 8 & 18 & +10/$-$0 (0.002) & 24 & 76 & 8 & 13\\
E2B & B & 40.2 & 8 & 15 & +8/$-$1 (0.039) & 28 & 72 & 32 & 27\\
E2B & C & 46.4 & 8 & 16 & +9/$-$1 (0.021) & 31 & 69 & 32 & 27\\
E4B & A & 28.8 & 23 & 29 & +6/$-$0 (0.031) & 35 & 65 & 10 & 29\\
E4B & B & 51.4 & 23 & 30 & +7/$-$0 (0.016) & 37 & 63 & 34 & 48\\
\bottomrule
\end{tabular}
\end{table}

\begin{table}[H]
\centering
\caption{The pools of~\cref{tab:poolsfull} restricted to one source of candidates. Resampled only: the agent's patch and ERS's own edits. Agent runs only: the patches of the five agent runs. Columns as in~\cref{tab:poolsfull}.}
\label{tab:poolssrc}
\small
\begin{tabular}{@{}llcccccc@{}}
\toprule
 & & \multicolumn{3}{c}{Resampled only} & \multicolumn{3}{c}{Agent runs only}\\
\cmidrule(lr){3-5}\cmidrule(l){6-8}
Model & Pool & Picked & $\pm$ ($p$) & Written & Picked & $\pm$ ($p$) & Written\\
\midrule
E2B & A & 14 & +6/$-$0 (0.031) & 19 & 16 & +8/$-$0 (0.008) & 17\\
E2B & B & 13 & +6/$-$1 (0.125) & 24 & 16 & +8/$-$0 (0.008) & 17\\
E2B & C & 14 & +7/$-$1 (0.070) & 27 & 16 & +8/$-$0 (0.008) & 17\\
E4B & A & 26 & +3/$-$0 (0.250) & 31 & 29 & +6/$-$0 (0.031) & 33\\
E4B & B & 29 & +6/$-$0 (0.031) & 35 & 30 & +7/$-$0 (0.016) & 33\\
\bottomrule
\end{tabular}
\end{table}

In E4B's pool B, the agent-runs-only pool is scored with pool B's tests, which is why it reaches 30 (\cref{tab:poolssrc}).

\subsection{Selection rules}

\begin{table}[H]
\centering
\caption{Selection rules on the budget pools. CodeT was recorded before E4B's pool-B run; the others are sensitivity checks.}
\label{tab:rules}
\small
\begin{tabular}{@{}lcccc@{}}
\toprule
Rule & E4B pool B: picked & $\pm$ ($p$) & E2B pool C: picked & $\pm$ ($p$)\\
\midrule
CodeT & 30 & +7/$-$0 (0.016) & 16 & +9/$-$1 (0.021)\\
flip count & 30 & +10/$-$3 (0.092) & 17 & +10/$-$1 (0.012)\\
CodeT+agreement & 29 & +9/$-$3 (0.146) & 18 & +11/$-$1 (0.006)\\
test score & 29 & +9/$-$3 (0.146) & 17 & +10/$-$1 (0.012)\\
behavioural agreement & 26 & +6/$-$3 (0.508) & 16 & +9/$-$1 (0.021)\\
\midrule
Written & 37 & & 31 & \\
\bottomrule
\end{tabular}
\end{table}

\subsection{Repository size and leakage}

\begin{table}[H]
\centering
\caption{Test split in thirds by repository size (non-test source files). Overlap: the resampling site overlaps the reference fix.}
\label{tab:reposize}
\small
\begin{tabular}{@{}lcccccc@{}}
\toprule
Third & Tasks & Median files & E4B overlap & E4B written & E2B overlap & E2B written\\
\midrule
smallest & 33 & 14 & 19 (58\%) & 13 & 17 (52\%) & 11\\
middle & 34 & 31.5 & 18 (53\%) & 9 & 13 (38\%) & 7\\
largest & 33 & 106 & 24 (73\%) & 15 & 20 (61\%) & 13\\
\bottomrule
\end{tabular}
\end{table}

A lenient leak flag marks a task whose statement contains a line the reference fix adds or a code-like token it introduces (45 of 100 tasks). On pool A, selection gains concentrate on flagged tasks: E2B 5 $\to$ 11 on the 45 flagged tasks and 3 $\to$ 7 on the other 55; E4B 11 $\to$ 15 and 12 $\to$ 14. No task is lost in either group.

\subsection{Released graded candidates}

The release holds 19 runs, 38,141 candidate records, 13,829 distinct patches (1,315 correct). One distinct patch was graded both ways across runs.

\section{Fine-tuning recipe}
\label{app:ft}

\paragraph{Data.} \emph{Reference-fix SFT}: 932 built non-test tasks were candidates; 238 had reference hunks outside the region, 265 touched other files and 1 had no region, leaving 428 pairs, of which 427 fit in 4,096 tokens. \emph{Self-distillation}: two rounds of reasoning-enabled sampling at the reference region on the 344 training tasks (24 samples per task), every sample graded by the unmodified grader, gave 1,727 correct edits on 119 tasks after the test-set guard; at most 6 per task were kept (481 examples), with the reasoning (thought channel and answer) or with the reasoning removed and no thinking token in the system prompt. \emph{DPO}: chosen = a correct own edit, rejected = an incorrect own edit of the same prompt, at most 4 pairs per task (186 pairs).

\paragraph{Trainer.} The trainer loads the served checkpoint and dequantizes the int4 weights to bf16 (text stack only). Adapter tensor names match the serving engine's layout, so the adapter is served directly. The chat template is rendered to text exactly as the server renders it; the loss is on completion tokens only; final-logit soft-capping is applied as in the model configuration. The validation split is by task, and the adapter with the best validation loss is kept (SFT). For DPO the reference policy is the initial adapter (scored once and cached), log-probabilities are summed over the whole completion (reasoning and answer), and a small likelihood anchor on the chosen completion guards against collapse; the adapter after the last epoch is served (held-out pair accuracy 0.53 before training, 0.79 after epoch 2, 0.68 after epoch 3).

\begin{table}[H]
\centering
\caption{Fine-tuning hyperparameters (E4B).}
\label{tab:hparams}
\small
\begin{tabularx}{\linewidth}{@{}lL@{}}
\toprule
Setting & Value\\
\midrule
Base weights & int4 QAT checkpoint served by the competition, dequantized to bf16\\
LoRA & rank 16, alpha 16, dropout 0.05\\
Target modules & \texttt{q\_proj k\_proj v\_proj o\_proj gate\_proj up\_proj down\_proj}\\
Optimizer & AdamW, weight decay 0, gradient clipping 1.0, seed 42\\
Schedule & 5\% warm-up, then cosine\\
SFT & learning rate $10^{-4}$, 2 epochs, gradient accumulation 8, max length 4,096 (8,192 with reasoning)\\
Validation & 25 examples, split by task; best validation loss kept\\
DPO & $\beta = 0.1$, learning rate $2\times 10^{-5}$, 3 epochs, gradient accumulation 4, max length 8,192, anchor 0.2\\
Software & transformers 5.13.1 with PEFT; served with vLLM 0.19.1 (\texttt{--enable-lora}, max rank 16)\\
Hardware & one 48\,GB GPU per arm for training, serving and generation\\
\bottomrule
\end{tabularx}
\end{table}

\paragraph{Sliding-window mask fix.} Gemma 4 has 35 sliding-window layers. My first trainer registered a custom attention function without a mask builder; the library then passed no attention mask, and those layers ran full causal attention in training while the served model applies the window. Per-token log-likelihoods differed by up to 0.48 nats between the training forward pass and serving. The fixed trainer builds the window mask; training and serving then agree within 0.001 for the base model and every adapter, and a unit test guards the mask.

\paragraph{Sanity checks, run before trusting any arm.} (1) \emph{Train/serve agreement}: mean negative log-likelihood of the completion tokens under the training forward pass, base and adapter, on trained and held-out examples, compared with the identical token ids scored by the served int4 model plus adapter. (2) \emph{Overfit test}: a deliberately overfit adapter (52 short own edits, 8 epochs, last checkpoint) reproduces its training edits in 90\% of samples against 15\% for the base model (4 samples per task).

\paragraph{Serving and evaluation.} The adapter generates the edits and the base model the reproduction tests, with 8 edits and 4 tests per task on the 100 test tasks, using the same regions and agent patches as the matching base run; every candidate is graded with the unmodified grader and compared per task with a sign test.

\section{The graded-candidate selection benchmark}
\label{app:benchmark}

\paragraph{Definition.} Each released selection record holds the candidate patches of one task with everything a selector may use at test time (applies, compiles, related-test outcomes, per-reproduction-test pass vector and failure signature, identical-patch cluster size) and the true outcome: \texttt{resolved}, the unmodified grader's verdict. A selector maps a record to one candidate label; its score is the number of tasks whose chosen candidate resolves. The ceiling is the number of written tasks.

\paragraph{Baselines.} CodeT picks 30 of 100 on \texttt{ers\_e4b\_v6} (37 written) and 16 of 100 on \texttt{ers\_e2b\_v7} (31 written); the agent's patch alone scores 23 and 8. The alternative rules of~\cref{tab:rules} are further baselines, and the learned logistic selector of~\cref{sec:learned} picks 27--28 and 19--20 under task-grouped cross-validation.

\paragraph{No-peeking rule.} A selector must not read \texttt{resolved} or any other held-out grade; a unit test checks this for the built-in rules. Because the candidate sources and rules of this paper were developed on the same 100 tasks, a new selector should be developed on the training-task runs (\texttt{ers\_e4b\_selfgen}, \texttt{ers\_e4b\_selfgen2}) and evaluated once on the test-split pools.

\section{Pipeline audit: defects found and fixed before the final numbers}
\label{app:audit}

The dated experiment log released with the data records defects found during the work and their fixes. Every number in this paper comes from the fixed code; results computed before a fix were withdrawn or regenerated.
\begin{enumerate}
  \item \textbf{Reproduction-test collection.} All reproduction tests of a candidate ran in one pytest call; one model-written file that failed to import stopped collection, and every test read as failing. With 32 tests per task, pools B and C had a reproduction signal on 2 of 100 tasks, so their first selection results were invalid. Fixed by continuing past collection errors; affected records were reselected (hidden grades unaffected).
  \item \textbf{Training attention mask.} The sliding-window mask bug of~\cref{sec:sanity}: every adapter trained before the fix was fitted to a different network than the one served. All arms were retrained with the fixed trainer.
  \item \textbf{Diff parser.} The changed-lines parser read the \texttt{+++ b/path} header as an added line, creating a phantom change in every file. This inflated the share of failed patches on the right definition and misplaced ERS regions for some module-level patches. Fixed; all affected analyses and regions were regenerated.
  \item \textbf{Selection checks.} Collection errors counted as zero failures (import-breaking candidates passed the related-test check); output truncation; non-anchored SEARCH matching; corrupted end-of-file-newline patches; stale bytecode risk. Fixed in a new selection version; the budget pools were reselected on it.
  \item \textbf{Training data.} The self-distillation validation split leaked training tasks; 8 training tasks shared an issue text with test tasks (now removed by a guard); the changed-lines-only loss never trained format tokens; DPO scored only the answer (now the full completion).
  \item \textbf{Analysis.} A figure had used the better of two rules per run, a choice that depends on hidden results (now CodeT throughout); per-edit correctness is now reported per sampled edit; resampled-only columns were added; the leak check was restricted to code-like tokens.
  \item \textbf{Result synchronization.} A parallel sharded selection run of E4B's pool B lost half its records to stale uploads overwriting fresh ones; the partial result was not reported, the sync was changed to upload only files a worker wrote, and the run was repeated. A separate sync step skipped same-size files; all result syncs now compare timestamps.
\end{enumerate}
The log also records the rule decision: after E2B's pool B gave the five rules within one task of each other, CodeT was fixed as the rule for E4B's pool-B run before any of its output existed, with the others reported as sensitivity checks. That decision was made before defect 1 was found; on the fixed runner the rules again stayed within one task on E2B, and the decision stood.

\section{Changes from the competition version}
\label{app:changes}

The version submitted to the competition's paper track was limited to 3,000 words. This version reports the same experiments and changes none of the numbers reported there. It adds three analyses, all computed on a CPU from the released graded candidates:
\begin{itemize}
  \item a learned selector over the test-time signals, evaluated with task-grouped cross-validation and across the two models (\cref{sec:learned}, \cref{tab:learned});
  \item 95\% bootstrap intervals over tasks for the budget cells and for the written shares of single-site and multi-site tasks (\cref{tab:ci});
  \item the written share split by candidate source, by kind of multi-site fix and by leak flag (\cref{tab:sitesplit}).
\end{itemize}
It also restores material that did not fit: the related-work section; the per-repository pool funnel, the causes of failed verification and the public-task funnel (\cref{app:pool}); the audit of the competition's code graphs and the statistics of the released call graphs (\cref{app:pool,app:graphs}); the resampling-site and reference-site tables (\cref{tab:site,tab:refsite}); the budget by fix size (\cref{tab:structure}); the full fine-tuning comparison and the mechanism table (\cref{tab:ft,tab:ftmech}); the prompts (\cref{app:prompts}); the per-run tables (\cref{app:runs}); the fine-tuning recipe (\cref{app:ft}); the benchmark definition (\cref{app:benchmark}); and the pipeline audit (\cref{app:audit}).

Two statements are worded more carefully than in the competition version. The cost of finding is now described as a lower bound that is smaller than the cost of writing, and no longer as the smallest term for both models, because for E2B it is about as large as the gain from selection. The limitations section now also states that the reference-location test supplies a single region, that pool B contains pool A, and that only one statistical test was fixed in advance.

\end{document}